\documentclass[aps,pra,reprint,amsmath,longbibliography,floatfix]{revtex4-2}
\usepackage{newtxtext,newtxmath}
\usepackage{graphicx}
\usepackage{bm}
\usepackage{xcolor}
\definecolor{ink}{RGB}{20,78,117}
\usepackage[colorlinks=true,allcolors=ink]{hyperref}

\graphicspath{{figures/}}

\newcommand{\Lo}{\mathrm{Long}}
\newcommand{\Ru}{\mathrm{Rung}}
\newcommand{\loc}{\mathrm{loc}}
\newcommand{\glob}{\mathrm{glob}}
\newcommand{\pair}[1]{\left\langle #1\right\rangle_O}

\begin{document}
\title{Spatial Locality and Observable-Dependent Error Cancellation in Zero-Noise Extrapolation}

\author{Longhui Shen}
\email{thomasshen2022@gmail.com}
\affiliation{Basic Science Department, Wuchang Shouyi College, Wuhan 430064, China}
\author{Pan Zhao}
\affiliation{Basic Science Department, Wuchang Shouyi College, Wuhan 430064, China}
\date{\today}

\begin{abstract}
Total energy is widely used to benchmark error mitigation in digital quantum simulations, yet lower energy bias does not ensure improved accuracy for other observables on the same compiled circuit. In twelve-qubit kicked Ising and spinless $t$--$V$ circuits under post-gate biased Pauli noise at fault probability $p=10^{-3}$, global folding reduces the absolute energy bias nearly tenfold and twofold relative to local folding while degrading staggered order parameters over twentyfold, even though both Ising energy components worsen individually. For complete odd-fold Richardson extrapolation under stationary, independent Pauli noise, both protocols share a post-gate first-order residual and differ at second order through a gate-pair folding susceptibility independent of order $k\ge 2$; their relative sign sets the weak-noise preference, which higher-order terms can reverse at finite noise. Recompiling controlled-NOT into equivalent controlled-$Z$ gates preserves this residual identically while flipping the energy susceptibility and reversing both finite-noise preferences; symmetric gate noise instead removes the first-order residual and shrinks the continuous cancellation window as $O(p^{k-1})$. Although the three-fold backward causal cone bounds the susceptibility independently of system size for fixed-depth local circuits, shorter parity strings on finite fermionic ladders damp the folding displacement, weakening energy cancellation under global folding while improving density-imbalance accuracy.
\end{abstract}
\maketitle

\section{Introduction}
Digital quantum simulations of spin and fermionic lattice models routinely measure several observables on the same compiled circuit, combining total energy with local order parameters such as staggered magnetization or density imbalance~\cite{stanisic,kim,haghshenas}. Because reference energies are often known independently or bounded variationally, energy accuracy serves as a natural criterion when selecting an error-mitigation protocol or a fermion-to-qubit mapping. A lattice Hamiltonian, however, combines noncommuting diagonal and off-diagonal terms, whereas occupation-basis order parameters are purely diagonal. Recent benchmarking work has pointed out that strong noise and signal decay can create misleading extrapolation gains~\cite{koster}. Here we show that a subtler discrepancy already arises at weak noise and for exact expectation values free of sampling uncertainty: when the residual error operator projects with opposite signs onto different parts of the Hamiltonian, benchmarking by total energy relative to the ideal Trotter evolution can favor a protocol or encoding that severely degrades other observables extracted from the same noisy evolution.

Zero-noise extrapolation (ZNE) estimates noise-free expectation values by combining measurements taken at amplified error rates through Richardson or multi-exponential fits~\cite{li,temme,endo,kandala,cai21,qin2022cpb,kimscale,cai23}. In digital circuits, noise is commonly amplified by inserting inverse gates or inverse circuit passes through local, global, or layerwise folding~\cite{digital,he,pascuzzi,mari,russo,sohn}, and where those inversions sit changes how the circuit responds to temporally correlated errors and noncommuting fault orderings~\cite{schultz,henao,bar}. Studies of pulse-level inverse evolution have shown that global KIK mitigation acquires cross-layer Magnus commutators at second order, which layerwise inversions eliminate~\cite{bar}. Removing those commutator terms does not automatically make a given observable more accurate, though, because they can either reinforce or cancel the remaining extrapolation bias. Related work on spatial locality has shown that finite propagation speed bounds coherent Trotter errors~\cite{heyl,childs,yu}, dilutes gate noise in intensive local observables~\cite{granet}, and restricts unfolded error-mitigation residuals to finite causal cones~\cite{tran}. In fermionic simulations, the fermion-to-qubit mapping directly shapes these cones. Standard Jordan--Wigner parity strings can stretch across the entire register~\cite{jw,havlicek}, Bravyi--Kitaev trees reduce operator weight to $O(\log N)$ without extra qubits~\cite{bk}, and superfast or two-dimensional compact encodings keep operator weight constant by introducing auxiliary qubits~\cite{vc,setia,steudtner,derby}, supporting recent break-even experiments~\cite{nig}. Noise-stability bounds under correlation decay~\cite{gonzalez} and tailored mitigation schemes for fermionic mappings~\cite{papic} further motivate local encodings. Even so, making a circuit less sensitive to noise amplification only bounds how much global and local folding can differ; when a nonlocal mapping produces a folding displacement that opposes the underlying local bias, suppressing that displacement removes beneficial cancellation along with potential error growth.

\begin{figure*}[t]
\includegraphics[width=\textwidth]{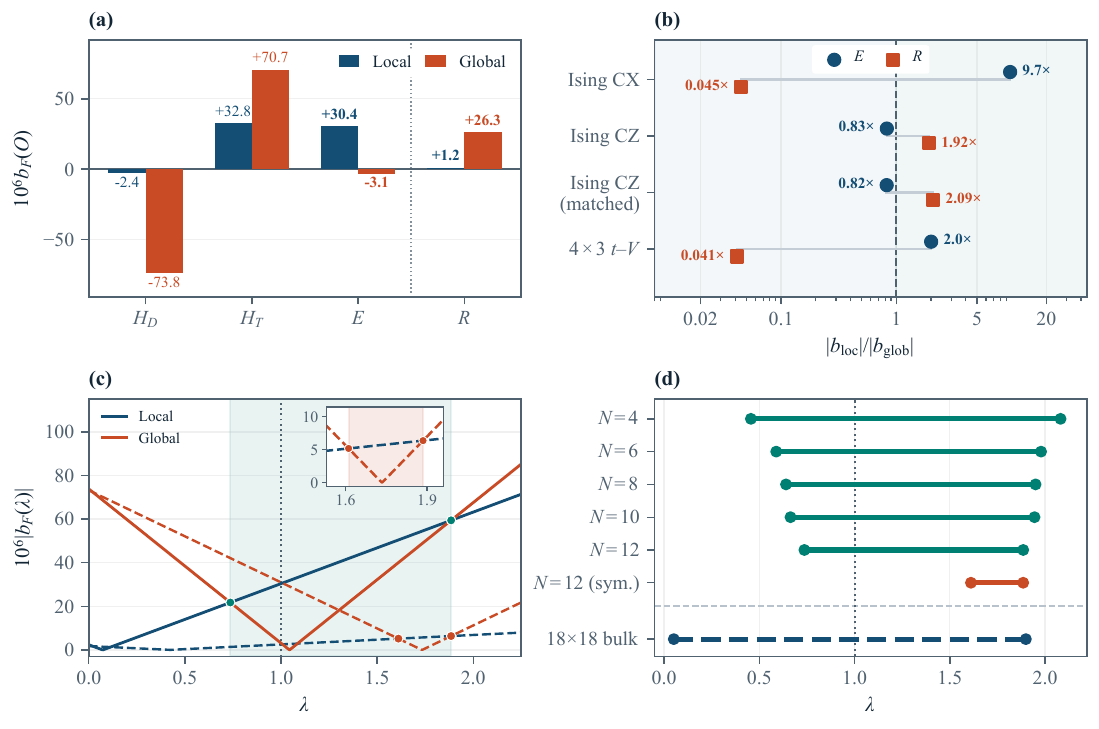}
\caption{\label{f1}Observable-dependent protocol ranking at fixed ideal evolution ($p=10^{-3}$, $\eta=100$, $\gamma=0.1$, $k=2$, unless otherwise indicated). (a)~Signed biases $b_F(O)$ of the twelve-qubit kicked Ising ($\mathrm{CX}$) circuit under post-gate noise for the diagonal energy component $H_D$, transverse component $H_T$, total energy $E = H_D + H_T$, and staggered magnetization $R$. (b)~Protocol bias ratio $|b_\loc|/|b_\glob|$ for $E$ and the order parameter $R$ (staggered magnetization in Ising and density imbalance in $t$--$V$) across Ising $\mathrm{CX}$, equivalent $\mathrm{CZ}$ compilations (at equal $p$ and fault-weight-matched $p_{\mathrm{CZ}}$), and the $4\times 3$ $\Lo$--$\mathrm{HI}$ spinless $t$--$V$ circuit. Ratios below and above unity favor local and global folding, respectively. (c)~Absolute biases $|b_F(\lambda)|$ for $O(\lambda)=H_D+\lambda H_T$ on Ising $\mathrm{CX}$: solid curves denote post-gate noise (after each gate) and dashed curves symmetric noise (half-channel before and after each gate). Dots mark the crossing roots, and shading marks the global-folding windows for post-gate noise (main panel) and symmetric noise (inset). (d)~Global-folding winning intervals for finite patches of $N$ qubits at $p=10^{-3}$ under post-gate noise (first five rows) and symmetric noise ($N=12$, sym.), followed by the $18\times 18$ interior bulk weak-noise limit $p\to0^+$ (bottom, dashed). For $N=12$ under post-gate noise, the limiting interval as $p\to0^+$ is approximately $(0.021,1.96)$. The vertical dotted lines in (c) and (d) indicate the physical energy $E=O(1)$.}
\end{figure*}

To understand when and why different observables disagree on the best mitigation strategy, we analyze native gate-pair fault orderings under complete odd-fold Richardson extrapolation, building on commutator expansions~\cite{bar} and causal-cone locality arguments~\cite{tran}. We show that local and global folding share a common first-order residual and separate at second order through an order-independent folding susceptibility. We then probe the competition between these two terms in three ways. Keeping the ideal circuit evolution fixed, we first recompile controlled-NOT ($\mathrm{CX}$) gates into controlled-$Z$ ($\mathrm{CZ}$) sequences to flip the folding susceptibility without altering the first-order residual, and next replace post-gate noise with symmetric noise placement to remove the first-order residual at fixed folding susceptibility. Finally, keeping the physical fermionic model fixed, we vary the fermion-to-qubit mapping across longitudinal and rung Jordan--Wigner orderings and the two-dimensional $\mathrm{Compact}$ encoding to see how spatial locality regulates folding displacements across lattice geometries and noise strengths.

\section{Observable-Dependent Cancellation and Microscopic Origin}
\subsection{Component masking and compilation reversal}
Figure~\ref{f1}(a) illustrates how total energy can favor global folding even when both grouped parts of the Hamiltonian become less accurate. We simulate two periods of a twelve-qubit ($4\times 3$) kicked Ising circuit initialized in a N\'eel state under post-gate biased Pauli noise, using representative dephasing bias $\eta = 100$, single-to-two-qubit fault ratio $\gamma = 0.1$, two-qubit endpoint fault probability $p = 10^{-3}$, and second-order ($k = 2$) Richardson extrapolation. All extrapolated biases are evaluated against the noise-free output of the same Trotterized circuit. Splitting the intensive energy density $E$ (referred to hereafter simply as the energy) into its diagonal part $H_D$, comprising the Ising couplings and longitudinal field, and its transverse-field part $H_T$ reveals that switching from local to global folding worsens $H_D$ by more than an order of magnitude and $H_T$ more than twofold. The two global biases nearly cancel in the sum. The absolute energy bias falls almost tenfold, while the absolute bias of the staggered magnetization $R$ rises more than twentyfold [Fig.~\ref{f1}(a)]. These large ratios reflect the near-zero biases of global folding for $E$ and local folding for $R$ at this noise strength.

A closely analogous split arises in Fig.~\ref{f1}(b) for a twelve-qubit ($4\times 3$), two-step Trotter evolution of the spinless $t$--$V$ model initialized in a checkerboard state under the longitudinal ($\Lo$) Jordan--Wigner ordering and row-by-row ($\mathrm{HI}$) bond schedule. Global folding slightly reduces the bias on the hopping part $H_T$ while pushing the interaction part $H_D$ negative. This partial cancellation halves the absolute energy bias, while the absolute bias of the staggered density imbalance $R$ grows more than twentyfold.

Experiments have previously noted that ZNE accuracy depends on the native two-qubit gate decomposition~\cite{kimscale}. To separate fault-ordering effects from bare gate counts, we replace each $\mathrm{CX}$ gate in the kicked Ising circuit with its equivalent Hadamard-conjugated $\mathrm{CZ}$ sequence. This $\mathrm{CZ}$ compilation implements the exact same ideal unitary and preserves the first-order residual identically for every observable (Appendix~\ref{app:derivations}). Nevertheless, as seen in Fig.~\ref{f1}(b), the preferred protocol flips for both observables: energy now favors local folding, whereas staggered magnetization favors global folding. Rescaling the fault probability of the $\mathrm{CZ}$ circuit to match the expected per-pass fault weight of the $\mathrm{CX}$ compilation (full circuit and model conventions are collected in Appendix~\ref{app:conventions}) leaves both reversed bias ratios virtually unchanged in Fig.~\ref{f1}(b), showing that the reversal cannot be attributed to bare gate count and instead reflects the reordered multi-fault contributions of the $\mathrm{CZ}$ compilation.

\subsection{Shared first-order residual and folding susceptibility}
To trace these reversals to microscopic gate errors, consider an ideal unitary circuit $U$ composed of $M$ native gates $g_1, \dots, g_M$ subject to stationary, independent gate noise of fault probability $p$, with ideal state preparation and measurement (ideal SPAM). Complete odd-fold noise amplification evaluates the circuit at odd fold factors $s = 2n+1$ for integer $n \ge 0$, replacing each native gate $g_a$ by $g_a(g_a^\dagger g_a)^n$ under local folding ($\loc$) and the full circuit by $U(U^\dagger U)^n$ under global folding ($\glob$), with noise acting on every forward and inverse gate visit~\cite{digital,he,pascuzzi,majumdar}. Denoting the noisy output state at fold factor $s$ under protocol $F \in \{\loc,\glob\}$ by $\rho_{F,s}$ and the ideal output state by $\rho_0$, the order-$k$ Richardson extrapolated bias of a Hermitian observable $O$ is
\begin{equation}
 b_F(O) = \mathrm{Tr}\!\left[O\left(\sum_{j=0}^{k} w_j \rho_{F,s_j} - \rho_0\right)\right],
 \label{eq:bias}
\end{equation}
evaluated at odd fold factors $s_j = 2j+1$ with weights satisfying
\begin{equation}
 \sum_{j=0}^{k} w_j = 1, \qquad \sum_{j=0}^{k} w_j s_j^h = 0 \quad (1 \le h \le k).
 \label{eq:rich_weights}
\end{equation}
At second order ($k = 2$), the fold factors $1, 3, 5$ carry weights $15/8, -10/8, 3/8$.

It is convenient to decompose the local and global biases into their midpoint $m$ and folding displacement $\Delta$,
\begin{align}
 m &= \frac{b_\glob + b_\loc}{2}, \qquad \Delta = b_\glob - b_\loc, \label{eq:midpoint_disp}\\
 b_\glob^2 - b_\loc^2 &= 2 m \Delta, \qquad \bigl||b_\glob| - |b_\loc|\bigr| \le |\Delta|. \label{eq:bias_diff}
\end{align}
Equation~(\ref{eq:bias_diff}) shows that global folding achieves smaller absolute bias than local folding whenever $m$ and $\Delta$ have opposite signs, while $|\Delta|$ bounds how much the two protocols can differ. Under finite measurement statistics with independent measurement groups, adding estimator variances turns Eq.~(\ref{eq:bias_diff}) into the mean-squared-error difference
\begin{align}
 &\mathrm{MSE}(\hat{O}_\glob) - \mathrm{MSE}(\hat{O}_\loc) \nonumber\\
 &\qquad = 2 m \Delta + \mathrm{Var}(\hat{O}_\glob) - \mathrm{Var}(\hat{O}_\loc).
 \label{eq:mse_diff}
\end{align}
As circuit structure or $p$ varies, the preferred protocol can flip either when $\Delta$ changes sign or when $m$ crosses zero. Moreover, because $b_\loc$ and $b_\glob$ act linearly on the space of Hermitian operators, one protocol can outperform the other across all observables simultaneously only in the degenerate case where their residual error operators are collinear with proportionality factor of magnitude at most unity (Appendix~\ref{app:derivations}). Whenever the two residual operators are linearly independent, different observables necessarily disagree on the better folding protocol.

Motivated by Pauli twirling and randomized compiling~\cite{wallman,hashim}, we model gate errors by independent single-qubit Pauli channels at each gate endpoint, with fault probability $p$ per endpoint on two-qubit gates and $\gamma p$ on single-qubit gates. Conditional on a fault, transverse $X$ and $Y$ errors occur with equal probability, while the ratio of $Z$ to total transverse error weight defines the dephasing bias $\eta$, interpolating between biased ($\eta = 100$) and pure ($\eta \to \infty$) dephasing. Under post-gate noise, the error channel follows each forward or inverse gate; under symmetric noise, the square-root channel is split equally before and after each gate.

In the interaction picture, let $\mathcal{U}_a$ be the ideal unitary superoperator prefix through gate $a$, and denote the Heisenberg-evolved expectation of a superoperator $X$ acting on the initial state $\rho_{\mathrm{in}}$ by
\begin{equation}
 \pair{X} = \mathrm{Tr}\!\left[O U X(\rho_{\mathrm{in}}) U^\dagger\right].
 \label{eq:pair_def}
\end{equation}
Let $\mathcal{A}_a$ and $\mathcal{B}_a$ be the $O(p)$ interaction-picture noise generators of a forward visit $g_a$ and an inverse visit $g_a^\dagger$, respectively. Because an odd fold runs every gate one more time forward than in inverse, local and global folding accumulate the exact same $O(p)$ expectation shift (Appendix~\ref{app:derivations}). By Eq.~(\ref{eq:rich_weights}), Richardson extrapolation eliminates the piece proportional to $s$ and leaves a shared first-order residual bias independent of both protocol $F$ and extrapolation order $k$:
\begin{equation}
 b_F^{(1)} = p d, \qquad d = \frac{1}{2}\pair{\sum_a (\mathcal{A}_a - \mathcal{B}_a)}.
 \label{eq:first_order}
\end{equation}
Under post-gate noise, an error following $g_a^\dagger$ acts on the input side of $g_a$, so $\mathcal{A}_a$ and $\mathcal{B}_a$ differ whenever gate $a$ fails to commute with its local noise channel. Along each qubit wire, consecutive gate contributions telescope, leaving only circuit boundary terms and internal transitions between single- and two-qubit fault probabilities (Appendix~\ref{app:derivations}); post-gate asymmetry therefore generically leaves a nonzero linear residual $pd$.

The strong scale separation between energy and diagonal order parameters becomes transparent in the pure-dephasing limit ($\eta \to \infty$) at uniform fault probability ($\gamma = 1$) starting from a computational-basis state. In this limit, applying a register-wide half-dephasing channel conjugates symmetric noise into post-gate noise gate by gate while leaving the initial state invariant (Appendix~\ref{app:derivations}). Expanding that single output half-dephasing layer to first order in $p$ yields
\begin{equation}
 d_D = d_R = 0, \qquad d_E = -2\langle H_T\rangle_0,
 \label{eq:gamma1_limit}
\end{equation}
where the vanishing values hold for any $Z$-diagonal observable and the nonzero energy residual holds for Jordan--Wigner hopping strings, each of which carries two transverse $X/Y$ endpoints. Lowering $\gamma$ to $0.1$ introduces small interior telescoping terms where single- and two-qubit gates meet, giving $d_R$ a nonzero, schedule-dependent value while keeping $|d_R|$ far smaller than $|d_E|$.

At second order in $p$, single-gate corrections and repeated faults on the same gate coincide between local and global folding, so the two protocols first separate through pairs of distinct gates $a < b$. Local folding finishes all visits to gate $a$ before reaching gate $b$, whereas global folding interleaves passes across the entire circuit and reverses a quadratic number of forward and inverse visit pairs (Appendix~\ref{app:derivations}). Summing over visit directions combines the forward and inverse generators at each gate into
\begin{equation}
 \mathcal{Q}_a = \mathcal{A}_a + \mathcal{B}_a,
 \label{eq:q_gen}
\end{equation}
and collects every reordered gate pair into the superoperator commutator of $\mathcal{Q}_a$ and $\mathcal{Q}_b$. Applying Eq.~(\ref{eq:rich_weights}) for any extrapolation order $k \ge 2$ yields the folding displacement
\begin{align}
 \Delta^{(k)} &= p^2 q + p^3 r^{(k)} + O(p^4), \label{eq:delta_exp}\\
 q &= \sum_{a<b} K_{ab}, \qquad K_{ab} = -\frac{1}{8}\pair{[\mathcal{Q}_a, \mathcal{Q}_b]}. \label{eq:q_comm}
\end{align}
Equation~(\ref{eq:q_comm}) defines the second-order folding susceptibility $q$, extending the cross-layer commutator structure of pulse-level KIK mitigation~\cite{bar} to native gate pairs and showing that $q$ is independent of $k \ge 2$, with order dependence entering only at $O(p^3)$ through $r^{(k)}$. Because $\mathcal{Q}_a$ and $\mathcal{Q}_b$ live in the interaction picture, intervening entangling gates can prevent them from commuting even when gates $a$ and $b$ act on disjoint qubits. Conversely, in any pure Clifford circuit under independent Pauli noise and fixed inverse gates, all interaction-picture Pauli channels commute and $\Delta$ vanishes identically to all orders in $p$.

\begin{table}[t]
\caption{\label{tab:dual_origin}Weak-noise coefficients ($d$, $q$) and protocol winners for the twelve-qubit post-gate benchmarks in Fig.~\ref{f1} ($\eta=100$, $\gamma=0.1$, $k=2$). Since $b_\glob^2 - b_\loc^2 = 2 p^3 dq + O(p^4)$, $dq < 0$ favors global ($\mathrm{Glob}$) and $dq > 0$ favors local ($\mathrm{Loc}$) folding as $p \to 0^+$.}
\footnotesize
\setlength{\tabcolsep}{2.0pt}
\begin{ruledtabular}
\begin{tabular}{llrrcc}
Model & Obs. & \multicolumn{1}{c}{$d$} & \multicolumn{1}{c}{$q$} & $p\!\to\!0^+$ & $p\!=\!10^{-3}$\\ \hline
Ising ($\mathrm{CX}$) & $H_D$ & $-5.98\!\times\!10^{-4}$ & $-59.3$ & Loc & Loc\\
 & $H_T$ & $+2.85\!\times\!10^{-2}$ & $+30.2$ & Loc & Loc\\
 & $E$ & $+2.79\!\times\!10^{-2}$ & $-29.1$ & Glob & Glob\\
 & $R$ & $+4.71\!\times\!10^{-4}$ & $+21.0$ & Loc & Loc\\ \hline
Ising ($\mathrm{CZ}$) & $H_D$ & $-5.98\!\times\!10^{-4}$ & $-2.5$ & Loc & Glob\\
 & $H_T$ & $+2.85\!\times\!10^{-2}$ & $+20.5$ & Loc & Loc\\
 & $E$ & $+2.79\!\times\!10^{-2}$ & $+18.0$ & Loc & Loc\\
 & $R$ & $+4.71\!\times\!10^{-4}$ & $+3.8$ & Loc & Glob\\ \hline
$t$--$V$ & $H_D$ & $+9.98\!\times\!10^{-4}$ & $-859.0$ & Glob & Loc\\
 & $H_T$ & $+4.63\!\times\!10^{-1}$ & $-304.1$ & Glob & Glob\\
 & $E$ & $+4.64\!\times\!10^{-1}$ & $-1163.1$ & Glob & Glob\\
 & $R$ & $+6.98\!\times\!10^{-2}$ & $-1039.0$ & Glob & Loc
\end{tabular}
\end{ruledtabular}
\end{table}

Substituting Eqs.~(\ref{eq:first_order}) and~(\ref{eq:delta_exp}) into Eq.~(\ref{eq:bias_diff}) gives the leading weak-noise expansion
\begin{equation}
 b_\glob^2 - b_\loc^2 = 2 p^3 d q + O(p^4).
 \label{eq:weak_sign}
\end{equation}
Whenever the product $dq$ is nonzero, its sign fixes the preferred protocol as $p \to 0^+$, favoring global folding when negative and local folding when positive. Table~\ref{tab:dual_origin} lists $d$ and $q$ across all three twelve-qubit benchmarks and separates both reversal routes. In the kicked Ising circuit, symmetry within each two-qubit interaction block keeps $d$ identical between the $\mathrm{CX}$ and $\mathrm{CZ}$ compilations for every observable (Appendix~\ref{app:derivations}), so recompiling varies $q$ at fixed $d$. Switching to $\mathrm{CZ}$ suppresses $|q(H_D)|$ by more than an order of magnitude and flips $q(E)$ from negative to positive, reversing the energy preference already in the weak-noise limit through a sign change of $\Delta$. Staggered magnetization $R$ under $\mathrm{CZ}$ instead retains positive $d$ and $q$, favoring local folding as $p \to 0^+$, yet by $p = 10^{-3}$ higher-order local terms drive $b_\loc(R)$ negative and flip the preference to global folding through a zero crossing of the midpoint $m$. An analogous finite-noise crossover distinguishes the two models: whereas the $\mathrm{CX}$ Ising circuit separates energy and magnetization already as $p \to 0^+$, all four observables in the $t$--$V$ benchmark have negative $dq$ and favor global folding at infinitesimal noise, with density imbalance splitting away only at finite noise near $p \sim 10^{-4}$ once its large negative folding displacement overtakes its small positive first-order residual.

\subsection{Noise-placement symmetry and continuous observable windows}
Having varied $q$ at fixed $d$ via gate compilation, we can instead eliminate $d$ at fixed $q$ by placing gate noise symmetrically before and after every gate. Under symmetric noise, forward and inverse gate visits share the same first-order interaction-picture generator for any gate set, forcing $d$ to vanish identically. For our native Clifford and $R_Z$ gates under axisymmetric Pauli noise, the pre- and post-gate half-channels also commute (Appendix~\ref{app:derivations}). Local folding then raises a single effective noisy channel per gate to the $s$th power, allowing order-$k$ Richardson extrapolation to cancel local errors through $O(p^k)$ and leave
\begin{equation}
 b_\loc^{(k)} = p^{k+1} u_k + O(p^{k+2}).
 \label{eq:sym_local}
\end{equation}

To track how removing $d$ alters observable preferences at fixed state preparation and noisy evolution, consider the continuous observable family
\begin{equation}
 O(\lambda) = H_D + \lambda H_T.
 \label{eq:o_lambda}
\end{equation}
Writing $b_F(\lambda) \equiv b_F(O(\lambda))$, substitution of Eq.~(\ref{eq:o_lambda}) into Eq.~(\ref{eq:bias_diff}) yields a quadratic difference of squared biases,
\begin{align}
 b_\glob^2(\lambda) - b_\loc^2(\lambda) &= 2 m_T \Delta_T (\lambda - \lambda_m)(\lambda - \lambda_\Delta), \label{eq:quad_lambda}\\
 \lambda_m &= -\frac{m_D}{m_T}, \qquad \lambda_\Delta = -\frac{\Delta_D}{\Delta_T}. \label{eq:lambda_roots}
\end{align}
Provided the transverse components $m_T$ and $\Delta_T$ are nonzero, the roots $\lambda_m$ and $\lambda_\Delta$ mark where the global and local biases match in magnitude with opposite or identical signs, respectively. They bracket a bounded global-folding window when $m_T$ and $\Delta_T$ share the same sign, as in the post-gate $\mathrm{CX}$ Ising circuit where the physical energy $\lambda = 1$ lies inside the interval, and a bounded local-folding window when their signs differ, as in the $t$--$V$ benchmark where $\lambda = 1$ sits outside in the global-folding region. Using the fact that the folding displacement vanishes at $\lambda_\Delta$, the window width $W_\lambda$ simplifies to
\begin{equation}
 W_\lambda = |\lambda_m - \lambda_\Delta| = \left|\frac{2 b_\loc(\lambda_\Delta)}{\Delta_T + 2 b_{\loc,T}}\right|.
 \label{eq:width}
\end{equation}

\begin{figure*}[t]
\includegraphics[width=\textwidth]{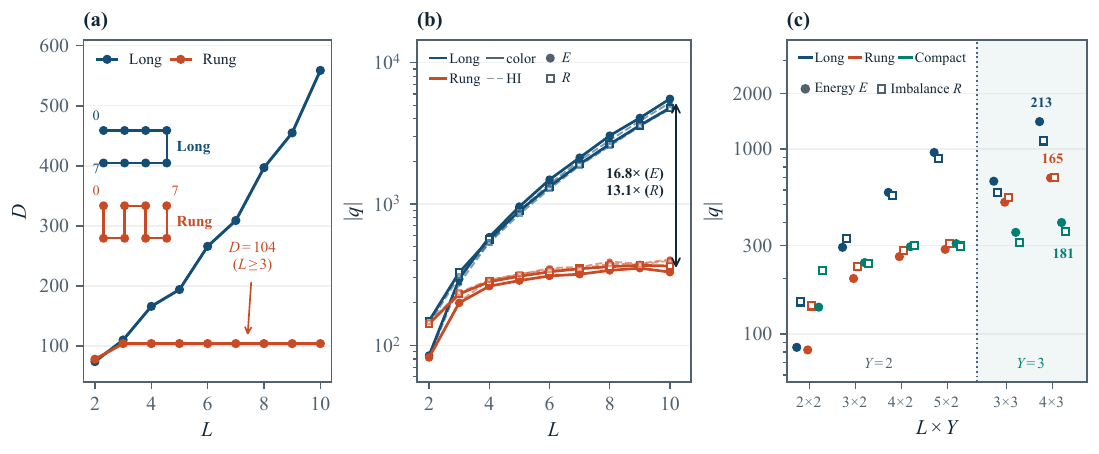}
\caption{\label{f2}Circuit depth and second-order folding susceptibility across fermionic encodings on spinless $t$--$V$ lattices ($\eta\to\infty$, $\gamma=0.1$, post-gate noise). (a)~Native circuit depth $D$ of the $\Lo$ and $\Ru$ Jordan--Wigner orderings under the bond-coloring schedule ($\mathrm{color}$), with $4\times2$ snake orderings numbered from site $0$ to site $7$. (b)~Susceptibility $|q|$ across $L=2$--$10$ for the bond-coloring (solid) and row-by-row ($\mathrm{HI}$, dashed) schedules. The annotated ratios at $L=10$ give $|q^{\Lo}(O)|/|q^{\Ru}(O)|$ under $\mathrm{color}$. (c)~Susceptibility $|q|$ for $\Lo$, $\Ru$, and two-dimensional $\mathrm{Compact}$ encodings across $Y=2$ ladders ($2\times2$--$5\times2$) and $Y=3$ grids ($3\times3$, $4\times3$) under $\mathrm{color}$; the colored numbers at $4\times3$ report native depths $D$ ($213$, $165$, and $181$ layers, respectively). In (b) and (c), filled circles denote energy $E$ and open squares denote density imbalance $R$; colors identify the encodings. Error bars show $1\sigma$ standard errors for sampled points, including inverse-variance-weighted combined pair batches in (c) (Appendix~\ref{app:conventions}).}
\end{figure*}

Expanding Eq.~(\ref{eq:width}) in the weak-noise limit separates post-gate from symmetric noise. Under post-gate noise, the linear local bias of Eq.~(\ref{eq:first_order}) dominates the denominator while the quadratic displacement of Eq.~(\ref{eq:delta_exp}) enters at higher order, so the window approaches a constant limiting width
\begin{equation}
 W_{\mathrm{post}}(0^+) = \left|\frac{d_D}{d_T} - \frac{q_D}{q_T}\right|.
 \label{eq:width_post}
\end{equation}
Under symmetric noise, substituting Eqs.~(\ref{eq:delta_exp}) and~(\ref{eq:sym_local}) into Eq.~(\ref{eq:width}) reverses this hierarchy: the local bias is now subleading to the quadratic displacement, collapsing the window around the limiting crossing root $\lambda_0$ as
\begin{align}
 W_{\mathrm{sym}}^{(k)} &= \frac{2|u_{k,D} + \lambda_0 u_{k,T}|}{|q_T|}\, p^{k-1} + O(p^k), \nonumber\\
 \lambda_0 &= -\frac{q_D}{q_T}.
 \label{eq:width_sym}
\end{align}
Equation~(\ref{eq:width_post}) requires $d_T q_T \neq 0$, yielding a finite positive limiting width when $d_D q_T - d_T q_D \neq 0$, whereas Eq.~(\ref{eq:width_sym}) holds under symmetric noise ($d_D = d_T = 0$) when $q_T \neq 0$ and $u_{k,D} + \lambda_0 u_{k,T} \neq 0$.

On the twelve-qubit $\mathrm{CX}$ Ising circuit, symmetrizing the gate noise leaves the energy folding displacement nearly unchanged while reducing the local bias and increasing the magnitude of the global bias by roughly an order of magnitude. Removing the shared first-order residual therefore reverses the preferred folding protocol, and the global-folding window contracts to a narrow strip above $\lambda = 1.6$ that excludes the physical energy, as shown in Fig.~\ref{f1}(c)--(d). Because $\Delta$ is insensitive to the shared first-order residual, comparing local and global estimates on individual Hamiltonian parts provides a direct diagnostic of hidden component cancellation whenever
\begin{equation}
 \bigl|\Delta(H_D) + \Delta(H_T)\bigr| \ll \bigl|\Delta(H_D)\bigr| + \bigl|\Delta(H_T)\bigr|.
 \label{eq:diag_cancel}
\end{equation}
To verify that the window contrast persists in the thermodynamic bulk, we evaluate the central $2\times 2$ unit cell of an $18\times 18$ open lattice by exact backward Heisenberg Pauli propagation, where the effective Pauli-support cone of the three-fold circuit remains strictly confined to the interior (Appendix~\ref{app:conventions}). Under post-gate noise, the bulk window remains broad as $p\to0^+$ [Fig.~\ref{f1}(d)]. Energy still favors global folding ($d_E q_E<0$), whereas staggered magnetization favors local folding ($d_R q_R>0$). For symmetric noise the window shrinks as $O(p^{k-1})$ for both $k = 2$ and $k = 3$ [Eq.~(\ref{eq:width_sym})].

\section{Spatial Locality and Encoding Reversal}
\subsection{Folded causal-cone bound and fermionic encodings}
Beyond gate compilation and noise placement at fixed circuit structure, spatial locality sets an asymptotic ceiling on the magnitude of the folding susceptibility $|q|$ in extended lattice simulations. As shown in Appendix~\ref{app:derivations}, $q$ is fixed entirely by the quadratic coefficient of the three-fold ($s = 3$) difference between local and global folding. Consider an intensive observable expressed as an average over bounded local terms $o_x$, with interaction-picture fault generators bounded in diamond norm:
\begin{equation}
 O = \frac{1}{N}\sum_x o_x, \qquad \|o_x\| \le h, \qquad \|\mathcal{Q}_a\|_\diamond \le g.
 \label{eq:local_obs}
\end{equation}
Because every Pauli noise channel is trace-preserving, gates outside the backward causal cone drop out identically. The unfolded causal cone of $U$ is nevertheless too narrow: an early fault outside the unfolded cone of $o_x$ can spread forward and then be carried into the support of $o_x$ during the inverse pass of the global three-fold circuit. A gate pair $(a,b)$ can therefore contribute to $o_x$ only when both gates lie inside the joint three-fold backward causal cone
\begin{equation}
 C_3(o_x) = C_{\loc,3}(o_x) \cup C_{\glob,3}(o_x)
 \label{eq:cone3}
\end{equation}
(Appendix~\ref{app:derivations}). Letting $s_{ab}$ count the local terms whose joint cone $C_3(o_x)$ contains both $a$ and $b$, a circuit of fixed native depth $D$ composed of bounded-range gates on a bounded-degree lattice has folded depth $3D$, which caps each cone volume at a system-size-independent constant $v_3$ and yields
\begin{align}
 |q| \le \sum_{a<b} |K_{ab}| &\le \frac{h g^2}{4N}\sum_{a<b} s_{ab} \nonumber\\
 &\le \frac{h g^2 v_3(v_3-1)}{8} = O(1).
 \label{eq:locality_bound}
\end{align}
Local gate connectivity thus keeps $|q|$ bounded independently of system size, whereas nonlocal parity strings enlarge $C_3(o_x)$ with lattice dimension and allow $|q|$ to grow.

We examine this scaling in two-step Trotter evolutions of the spinless $t$--$V$ model on open $L \times Y$ lattices initialized in the checkerboard state (model and circuit conventions are detailed in Appendix~\ref{app:conventions}). We first compare two Jordan--Wigner snake orderings executed under either the row-by-row ($\mathrm{HI}$) schedule or a parallel bond-coloring ($\mathrm{color}$) schedule using three colors on $Y = 2$ ladders and four on $Y = 3$ grids. The longitudinal ($\Lo$) ordering snakes along the legs of length $L$, stretching vertical-bond parity strings across index spans up to $2L - 1$; the rung ($\Ru$) ordering snakes across the width $Y$, capping the span at $2Y - 1$. Within a given bond schedule, $\Lo$ and $\Ru$ implement the exact same sequence of physical two-site gates and generate the same ideal Trotter state. To reach circuits of up to twenty qubits, we evaluate these lattice scans under pure post-gate dephasing ($\eta \to \infty$); matched checks at $\eta = 100$ confirm close quantitative agreement for both $d$ and $q$ across all encodings and lattice geometries (Fig.~\ref{fig:eta} in Appendix~\ref{app:conventions}).

\begin{figure*}[t]
\includegraphics[width=\textwidth]{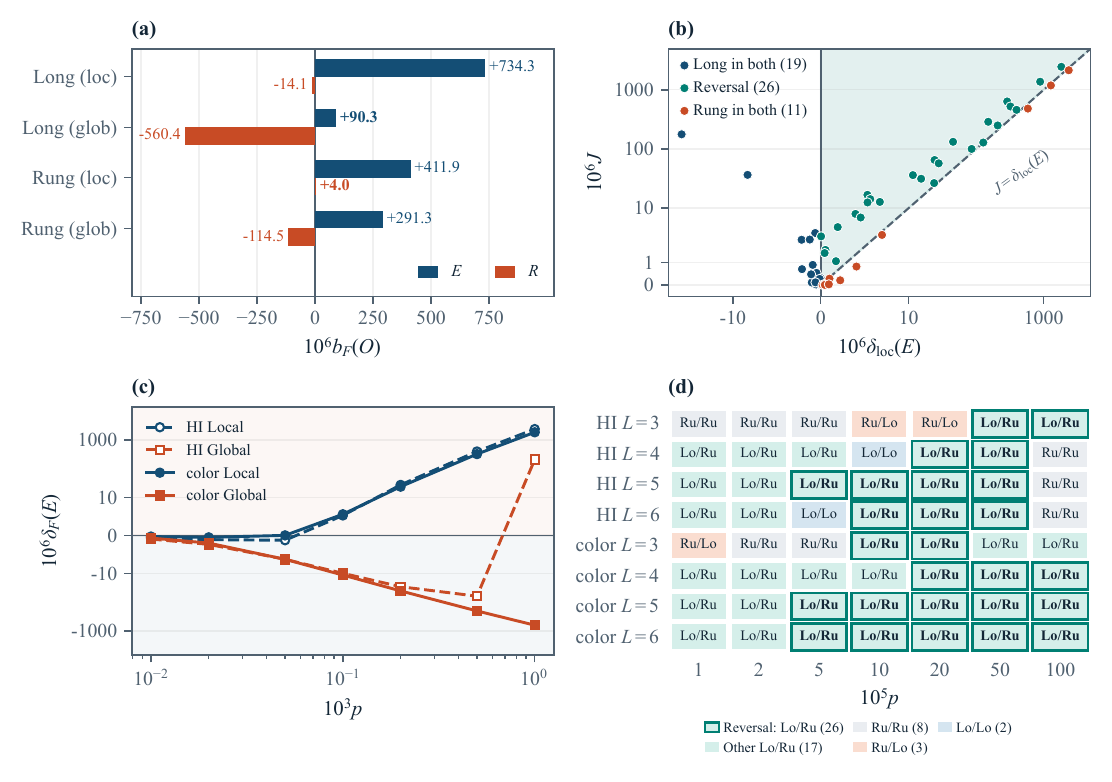}
\caption{\label{f3}Folding-induced encoding reversal and observable splitting across all 56 finite-noise ladder settings ($L=3$--$6$, $\eta\to\infty$, $\gamma=0.1$, post-gate noise). (a)~Signed biases $b_F(O)$ at $L=6$, $\mathrm{color}$, $p=5\times10^{-4}$ for all four encoding--folding combinations, showing energy cancellation alongside same-sign amplification in $\Lo$ imbalance and zero-crossing overshoot in $\Ru$ imbalance. (b)~Geometric map of the energy reversal relation $\delta_\glob(E)=\delta_\loc(E)-J$ on an $\mathrm{arcsinh}(10^6 x)$ scale preserving the diagonal $J=\delta_\loc(E)$. The shaded region $0<\delta_\loc(E)<J$ identifies settings where switching from local to global folding changes the preferred encoding from $\Ru$ to $\Lo$; the other points retain the same preferred encoding under both folding protocols. (c)~Energy gap $\delta_F(E)$ versus $p$ at $L=6$ ($\mathrm{HI}$ dashed, $\mathrm{color}$ solid), with the same $\mathrm{arcsinh}(10^6 x)$ scaling on the vertical axis. Positive and negative gaps favor $\Ru$ and $\Lo$, respectively. (d)~Preferred encodings under fixed global folding for $(E,R)$, where $\mathrm{Lo}$ and $\mathrm{Ru}$ denote $\Lo$ and $\Ru$; bold boxes mark all 26 energy reversals, every one of which is $\mathrm{Lo}/\mathrm{Ru}$. Numbers in the legends of (b) and (d) give counts of settings.}
\end{figure*}

On two-leg ladders ($L = 2$--$10$, up to $20$ qubits), $\Lo$ and $\Ru$ diverge rapidly in both native circuit depth $D$ and folding susceptibility $|q|$, as shown in Fig.~\ref{f2}(a)--(b). Under the $\mathrm{color}$ schedule, $D$ for $\Ru$ saturates at $104$ layers once $L \ge 3$, whereas the depth of $\Lo$ climbs linearly as its shared-parity $\mathrm{CX}$ ladders lengthen along the legs. Consistent with the fixed-depth scaling of Eq.~(\ref{eq:locality_bound}), $|q|$ levels off with $L$ under $\Ru$ while growing steadily under $\Lo$, exceeding $\Ru$ by more than an order of magnitude for both energy and density imbalance by $L = 10$.

Comparing the two Jordan--Wigner orderings against the two-dimensional $\mathrm{Compact}$ encoding~\cite{derby} across $Y = 2$ ladders and $Y = 3$ grids in Fig.~\ref{f2}(c) and Table~\ref{tab:compact} shows that encoding structure, rather than bare circuit depth alone, strongly affects $|q|$. On narrow $Y = 2$ ladders, $\Ru$ already keeps parity strings to span $3$ without auxiliary qubits, so $\mathrm{Compact}$ incurs an overhead in qubit count and native circuit depth and yields a slightly larger $|q_E|$ than $\Ru$. Once the lattice widens to $Y = 3$ and the $\Ru$ span increases to $5$, however, $\mathrm{Compact}$ achieves a smaller $|q|$ than both Jordan--Wigner orderings on $3\times 3$ and $4\times 3$ grids. In particular, on the twenty-qubit $4\times 3$ circuit, $\mathrm{Compact}$ cuts both $|q_E|$ and $|q_R|$ nearly in half relative to $\Ru$ despite requiring more native gates and greater native circuit depth (Table~\ref{tab:compact}).

On the finite lattices simulated here, the structural three-fold causal cone of Eq.~(\ref{eq:cone3}) already spans the entire register before the asymptotic $O(1)$ ceiling of Eq.~(\ref{eq:locality_bound}) sets in. Short-range encodings nonetheless suppress $|q|$ strongly on these finite clusters because shorter parity strings and local face-qubit couplings both reduce the summed weight of noncommuting elementary fault pairs and enhance internal sign cancellation among them. Under the $\mathrm{color}$ schedule, switching from $\Lo$ to $\Ru$ at $L = 10$ reduces the summed absolute magnitude of elementary single-Pauli fault-pair commutators (defined in Appendix~\ref{app:conventions}) by more than an order of magnitude while simultaneously lowering their net sign-retention fraction; going from $\Ru$ to $\mathrm{Compact}$ on $4\times 3$ likewise reduces both the cumulative pair weight and the sign-retention fraction (Appendix~\ref{app:conventions}).

\subsection{Finite-noise encoding reversal and observable splitting}
By Eq.~(\ref{eq:bias_diff}), damping $|q|$ restricts beneficial folding displacements and harmful ones alike. At finite fault probability $p$, which encoding achieves smaller extrapolated bias depends on the competition between the folding displacement and each encoding's own local bias. We map this competition across 56 ladder configurations spanning $L = 3$--$6$, both the $\mathrm{HI}$ and $\mathrm{color}$ schedules, and seven fault probabilities between $10^{-5}$ and $10^{-3}$ under pure post-gate dephasing ($\eta \to \infty$). To compare the two Jordan--Wigner orderings directly, we introduce the encoding bias gap $\delta_F(O)$ and excess displacement $J$,
\begin{align}
 \delta_F(O) &= \bigl|b_F^{\Lo}(O)\bigr| - \bigl|b_F^{\Ru}(O)\bigr|, \label{eq:enc_gap}\\
 J &= \bigl|\Delta^{\Lo}\bigr| - \bigl|\Delta^{\Ru}\bigr|. \label{eq:excess_disp}
\end{align}
In Eq.~(\ref{eq:enc_gap}), a positive gap favors $\Ru$ and a negative gap favors $\Lo$. Across all 56 energy evaluations, both encodings retain positive local and global biases, with the negative folding displacement trimming the positive local bias without overshooting zero; the global encoding gap therefore satisfies
\begin{equation}
 \delta_\glob(E) = \delta_\loc(E) - J.
 \label{eq:rev_relation}
\end{equation}
Because $J$ is positive everywhere on the grid, switching from local to global folding flips a local $\Ru$ advantage into a global $\Lo$ advantage whenever $\delta_\loc(E)$ lies between zero and $J$, and never reverses an energy preference in the opposite direction.

Figure~\ref{f3}(a) illustrates the signed biases at a representative reversal point. Consistent with the $\gamma = 1$ pure-dephasing limit of Eq.~(\ref{eq:gamma1_limit}), where negative hopping energy produces a positive first-order residual, both encodings start at $\gamma = 0.1$ with a sizable positive local energy bias that is further reinforced by positive third-order local terms, while a negative folding susceptibility drives a negative displacement under global folding. Because the folding displacement of $\Lo$ exceeds that of $\Ru$, global folding reduces the energy bias more strongly in $\Lo$ than in $\Ru$, placing $\Lo$ ahead of $\Ru$. As mapped in Fig.~\ref{f3}(b) and summarized in Table~\ref{tab:rev_counts}, this reversal occurs in every one of the eight $(L, \mathrm{schedule})$ series and accounts for 26 of the 56 grid points.

Truncating the perturbative expansions of all four extrapolated biases at $O(p^2)$ or $O(p^3)$ clarifies how higher-order terms shape these reversals (Table~\ref{tab:rev_counts}). A quadratic truncation misses most reversals, and on every missed setting the breakdown already occurs under local folding: omitting the steeper positive $O(p^3)$ local-bias growth of $\Lo$ misorders the two encodings before global folding is applied. Restoring the $O(p^3)$ terms corrects the local ordering across all missed points and recovers nearly all reversals with no overpredictions (Table~\ref{tab:rev_counts}). At stronger noise, this steeper third-order local penalty in $\Lo$ can eventually outgrow the excess displacement $J$ and end the reversal window, producing the nonmonotonic crossover seen in Fig.~\ref{f3}(c) at $L = 6$ under the $\mathrm{HI}$ schedule, where $\Ru$ returns to the lead at $p = 10^{-3}$; under the $\mathrm{color}$ schedule, the smaller local penalty and larger excess displacement keep $\Lo$ favored across the scanned range. Near the upper $\mathrm{HI}$ crossover, $O(p^4)$ and higher terms remain non-negligible and account for the two reversals missed by the cubic truncation (Appendix~\ref{app:finite_shot}).

Evaluating the staggered density imbalance $R$ on the same circuits reverses the global-folding preference in favor of $\Ru$ across most of the grid, including every energy-reversal point shown in Fig.~\ref{f3}(d). Because $R$ acts diagonally in the computational basis, its first-order residual vanishes at $\gamma = 1$ by Eq.~(\ref{eq:gamma1_limit}) and remains much smaller in magnitude than $d_E$ at $\gamma = 0.1$. At the representative point in Fig.~\ref{f3}(a), without a comparable positive first-order residual to cancel against, the negative folding displacement compounds an already negative local bias in $\Lo$ and pushes a small positive local bias in $\Ru$ deep into negative values. The larger displacement in $\Lo$ thus leads to a larger imbalance bias. Energy and imbalance favor different encodings at 46 of 56 settings under global folding and at 42 of 56 when the fold with smaller absolute bias is chosen separately for each encoding and observable (Table~\ref{tab:rev_counts}).

\section{Discussion and Conclusion}
In physical experiments, finite measurement statistics add sampling variance on top of extrapolation bias, so the mean-squared-error comparison between global and local folding follows Eq.~(\ref{eq:mse_diff}), while amplified extrapolation variance determines whether ZNE improves upon unmitigated ($\mathrm{Raw}$) estimation at all~\cite{krebsbach,bultrini,cirstoiu,alfaro}. Comparing theoretically optimal shot allocations based on known group variances across our twelve-qubit benchmarks in Fig.~\ref{fig:rmse} and Appendix~\ref{app:finite_shot} (an idealized benchmark that neglects variance-estimation overhead on hardware) shows that a large bias ratio does not automatically translate into a substantial finite-budget gain. On the $4\times 3$ $t$--$V$ circuit in Fig.~\ref{fig:rmse}(a)--(b), global folding achieves the lowest energy root-mean-squared error $\mathrm{RMSE}(E)$ across practical budgets, reducing energy RMSE by roughly $30\%$ at $10^6$ shots, whereas minimizing $\mathrm{RMSE}(R)$ for density imbalance favors unmitigated estimation at lower budgets and local folding at higher budgets. On the twelve-qubit $\mathrm{CX}$ kicked Ising circuit in Fig.~\ref{fig:rmse}(c)--(d), by contrast, the small absolute scale of the biases means that sampling variance masks the energy bias advantage until the total budget passes roughly $10^6$ shots, and even at $10^7$ shots the resulting RMSE reduction remains marginal (below $0.1\%$).

Because the shared first-order residual cancels out of the folding displacement in Eq.~(\ref{eq:midpoint_disp}), comparing local and global folding directly probes sensitivity to fault ordering rather than proximity to the noise-free value. On the twelve-qubit $\mathrm{CX}$ kicked Ising circuit, for example, switching from post-gate to symmetric noise leaves the relative cancellation of component displacements virtually unchanged, even though the preferred energy protocol flips from global to local folding and the cancellation ratio of the actual global biases changes by an order of magnitude (Appendix~\ref{app:conventions}). Even without an exact classical reference, however, measuring the individual Hamiltonian displacements between global and local folding and testing the cancellation condition of Eq.~(\ref{eq:diag_cancel}) provides a practical experimental warning sign that apparent energy stability rests on large opposite-sign shifts between noncommuting terms, motivating cross-checks with diagonal observables before selecting a folding protocol or fermionic mapping~\cite{koster}.

Our analytical treatment has focused on stationary, independent Pauli noise, ideal SPAM, fixed gate-inverse decompositions, and complete odd fold factors. On hardware, temporally correlated drift, compiler optimizations across folded layers, and multi-qubit crosstalk along extended parity ladders will modify the quantitative crossover points~\cite{schultz,majumdar,vandenberg,yan2023cpb}. Within the stationary independent-noise regime studied here, these results separate folding sensitivity from extrapolated accuracy: asymptotically, spatial locality constrains the second-order folding susceptibility, whereas at finite sizes the interplay of fault-pair weight, sign cancellation, and higher-order local bias determines whether a given observable benefits.

\begin{acknowledgments}
The authors acknowledge the computing facilities of the Basic Science Department, Wuchang Shouyi College. This research received no specific grant from any funding agency in the public, commercial, or not-for-profit sectors.
\end{acknowledgments}

\section*{Data and code availability}
The numerical data, simulation code, and figure-generation scripts supporting this work are openly available on Zenodo at~\cite{Shen2026}.

\section*{AI use disclosure}
The authors used ChatGPT-6.2 Astra to assist with code review, data consistency checks, and cross-checking figures against the text, and Gemini Neon for literature organization, citation-consistency checks, and language editing beyond basic grammar correction. All AI-assisted outputs and cited references were independently verified by the authors against the original code, data, and source publications. The authors reviewed all revised text and take full responsibility for the final content.

\appendix

\section{Analytical Derivations}
\label{app:derivations}
\subsection{First-order residual and $\mathrm{CX}$--$\mathrm{CZ}$ invariance}
Let $\mathcal{U}_a$ denote the ideal unitary superoperator prefix through native gate $a$, with $\mathcal{U}_0$ the identity. When a post-gate noise channel with linear generator $\mathcal{L}_a$ follows each forward visit $g_a$ or inverse visit $g_a^\dagger$, the corresponding $O(p)$ interaction-picture generators are
\begin{equation}
 \mathcal{A}_a = \mathcal{U}_a^{-1}\mathcal{L}_a\mathcal{U}_a, \qquad
 \mathcal{B}_a = \mathcal{U}_{a-1}^{-1}\mathcal{L}_a\mathcal{U}_{a-1}.
 \label{eq:a_ab_gen}
\end{equation}
At an odd fold factor $s$, every native gate is visited one more time forward than in inverse under both local and global folding. Summing the linear terms in Eq.~(\ref{eq:a_ab_gen}) produces the same $O(p)$ expectation shift in both protocols,
\begin{equation}
 \delta\langle O\rangle_{F,s}^{(1)} = \frac{p}{2}\sum_a \Bigl[s\pair{\mathcal{A}_a+\mathcal{B}_a} + \pair{\mathcal{A}_a-\mathcal{B}_a}\Bigr].
 \label{eq:a_lin_shift}
\end{equation}
Applying the Richardson weight conditions in Eq.~(\ref{eq:rich_weights}) cancels the $s$-proportional piece of Eq.~(\ref{eq:a_lin_shift}) and leaves the shared first-order residual of Eq.~(\ref{eq:first_order}).

To simplify $d$ along a single qubit wire $q$, let $a_1 < \dots < a_m$ index the native gates touching wire $q$, with rate multipliers $h_i$ taking values $\gamma$ or $1$ and bare single-wire generator $\mathcal{L}^{(q)}$. Because the intervening unitary evolution between consecutive visits acts exclusively on other qubits, it commutes with $\mathcal{L}^{(q)}$ and links adjacent generators in Eq.~(\ref{eq:a_ab_gen}) as
\begin{equation}
 \mathcal{B}_{a_i}^{(q)} = \mathcal{A}_{a_{i-1}}^{(q)} \equiv X_{i-1}, \qquad X_0 = \mathcal{L}^{(q)}.
 \label{eq:a_wire_link}
\end{equation}
Substituting Eq.~(\ref{eq:a_wire_link}) into the wire sum yields the telescoping identity
\begin{equation}
 \sum_{i=1}^{m} h_i(X_i - X_{i-1}) = h_m X_m - h_1 X_0 + \sum_{i=1}^{m-1} (h_i - h_{i+1}) X_i.
 \label{eq:a_telescope}
\end{equation}
Interior gates therefore cancel whenever consecutive visits on the same wire share the same fault probability, leaving only boundary terms and internal transitions where $h_i$ switches between $\gamma$ and $1$.

Applying Eq.~(\ref{eq:a_telescope}) proves that recompiling each two-qubit bond rotation from $\mathrm{CX}$ to $\mathrm{CZ}$, as given in Eq.~(\ref{eq:b_ising_decomp}), leaves the first-order residual unchanged for every observable. On the control wire $c$, the inserted Hadamard gates act only on the target wire $t$ and commute with $\mathcal{L}^{(c)}$, so the control-wire sum is identical. On wire $t$, any axisymmetric single-qubit Pauli generator splits into isotropic depolarizing and pure-dephasing parts,
\begin{align}
 \mathcal{L}^{(t)} &= 2 p_X \mathcal{D}_{\mathrm{dep}}^{(t)} + (p_Z - p_X)\mathcal{D}_Z^{(t)}, \label{eq:a_pauli_split}\\
 \mathcal{D}_{\mathrm{dep}}^{(t)} &= \frac{1}{2}\bigl(\mathcal{D}_X^{(t)} + \mathcal{D}_Y^{(t)} + \mathcal{D}_Z^{(t)}\bigr). \label{eq:a_dep_def}
\end{align}
Indexing the before- and after-block positions by $0$ and $7$ to match the seven-gate $\mathrm{CZ}$ block, where the two $\mathrm{CZ}$ gates connect steps $1$ to $2$ and $5$ to $6$, the central $R_Z$ rotation commutes with $\mathcal{L}^{(t)}$ in the three-gate $\mathrm{CX}$ block, whereas Eq.~(\ref{eq:a_telescope}) yields the target-wire sums
\begin{align}
 \Sigma_{\mathrm{CX}}^{(t)} &= X_7 - X_0, \label{eq:a_cx_eq}\\
 \Sigma_{\mathrm{CZ}}^{(t)} &= \gamma(X_7 - X_0) \nonumber\\
 &\quad + (1-\gamma)\bigl[(X_2 - X_1) + (X_6 - X_5)\bigr]. \label{eq:a_cz_eq}
\end{align}
For the dephasing part $\mathcal{D}_Z^{(t)}$ in Eq.~(\ref{eq:a_pauli_split}), both the full bond rotation and each $\mathrm{CZ}$ gate commute with $Z_t$, so every bracketed difference in Eqs.~(\ref{eq:a_cx_eq}) and~(\ref{eq:a_cz_eq}) vanishes. For the depolarizing part in Eq.~(\ref{eq:a_dep_def}), commutation with all single-qubit gates on wire $t$ equates the generator across every Hadamard and $R_Z$ gate, collapsing the two $\mathrm{CZ}$ differences in Eq.~(\ref{eq:a_cz_eq}) directly into Eq.~(\ref{eq:a_cx_eq}). By linearity, Eqs.~(\ref{eq:a_cx_eq}) and~(\ref{eq:a_cz_eq}) coincide as an exact superoperator identity for arbitrary coupling $j$, fault ratio $\gamma$, and dephasing bias $\eta$.

\subsection{Second-order commutator, symmetric noise, and pure-dephasing limit}
At second order in $p$, quadratic corrections from a single gate visit and pairs of visits to the same gate occur in the same chronological order under local and global folding, so they cancel in the difference between protocols. A discrepancy arises only for pairs of distinct gates $a < b$. Local folding completes all visits to gate $a$ before reaching gate $b$, whereas global folding alternates forward and inverse circuit passes across the entire register. Counting how many visits to gate $b$ precede later visits to gate $a$ across all alternating passes gives a quadratic number of reversed pairings of each forward and inverse type; collecting those four pairings via Eq.~(\ref{eq:q_gen}) yields
\begin{align}
 &[p^2]\,\mathrm{Tr}\!\left[O(\rho_{\glob,s} - \rho_{\loc,s})\right] \nonumber\\
 &\qquad = \frac{s^2 - 1}{8} \sum_{a<b} \pair{[\mathcal{Q}_a, \mathcal{Q}_b]}.
 \label{eq:a_second}
\end{align}
Applying Eq.~(\ref{eq:rich_weights}) for any $k \ge 2$ maps the quadratic fold prefactor in Eq.~(\ref{eq:a_second}) to $-1/8$, reproducing the $k$-independent folding susceptibility of Eq.~(\ref{eq:q_comm}). Evaluating Eq.~(\ref{eq:a_second}) at $s = 3$ expresses $q$ directly in terms of the three-fold circuits,
\begin{equation}
 q = \frac{1}{8}[p^2]\bigl(\langle O\rangle_{\loc,3} - \langle O\rangle_{\glob,3}\bigr).
 \label{eq:a_q_s3}
\end{equation}

Under symmetric noise placement, the interaction-picture channels of a forward gate and its inverse take the reversed product forms $\mathcal{X}_a\mathcal{Y}_a$ and $\mathcal{Y}_a\mathcal{X}_a$, whose linear generators satisfy
\begin{equation}
 \mathcal{A}_a^{\mathrm{sym}} = \mathcal{B}_a^{\mathrm{sym}} = \frac{\mathcal{A}_a + \mathcal{B}_a}{2}.
 \label{eq:a_sym_gen}
\end{equation}
By Eq.~(\ref{eq:a_sym_gen}), the first-order residual $d$ vanishes for any gate set, whereas the summed generator $\mathcal{Q}_a$ of Eq.~(\ref{eq:q_gen}), and hence the folding susceptibility $q$ in Eq.~(\ref{eq:q_comm}), remain identical to their post-gate values. For Clifford and $R_Z$ gates under axisymmetric Pauli noise, every $R_Z$ gate commutes with the noise half-channel and every Clifford gate preserves Pauli diagonality, so $\mathcal{X}_a$ and $\mathcal{Y}_a$ commute. Local folding at factor $s$ then raises a single effective channel per gate to the $s$th power; expanding to $O(p^j)$ yields a degree-$j$ polynomial in $s$ with zero constant term for every $j \ge 1$, which Eq.~(\ref{eq:rich_weights}) cancels through $j = k$ to give Eq.~(\ref{eq:sym_local}).

This symmetric-noise cancellation provides a direct derivation of Eq.~(\ref{eq:gamma1_limit}) under pure dephasing ($\eta \to \infty$) at uniform fault probability ($\gamma = 1$). Define the register-wide half-dephasing channel $\mathcal{T}$ through
\begin{align}
 \mathcal{T} &= \bigotimes_i \mathcal{D}_{p,i}^{1/2}, \qquad p_+ = \frac{1-\sqrt{1-2p}}{2}, \nonumber\\
 \mathcal{D}_{p,i}^{1/2}(\rho) &= (1-p_+)\rho + p_+ Z_i\rho Z_i.
 \label{eq:a_half_deph}
\end{align}
Because each factor acts trivially on other wires, conjugating any symmetric native gate by $\mathcal{T}$ transfers its leading half-channel onto the output side. Adjacent interior factors cancel across every folded circuit, and $\mathcal{T}^{-1}$ leaves any computational-basis initial state invariant, so linearity of Richardson extrapolation yields
\begin{equation}
 \mathcal{G}_{\mathrm{post}} = \mathcal{T}\mathcal{G}_{\mathrm{sym}}\mathcal{T}^{-1}, \qquad
 \rho_{\mathrm{post},F}^{\mathrm{ext}} = \mathcal{T}\bigl(\rho_{\mathrm{sym},F}^{\mathrm{ext}}\bigr).
 \label{eq:a_conj}
\end{equation}
By Eq.~(\ref{eq:sym_local}), the symmetric extrapolated state agrees with $\rho_0$ up to $O(p^2)$. In the Heisenberg picture, $\mathcal{T}^\dagger$ from Eq.~(\ref{eq:a_half_deph}) damps any Pauli string $P$ carrying $w_{XY}(P)$ transverse $X$ or $Y$ factors according to
\begin{equation}
 \mathcal{T}^\dagger(P) = \bigl[1 - w_{XY}(P)\,p + O(p^2)\bigr]P.
 \label{eq:a_heis_damp}
\end{equation}
Applying Eq.~(\ref{eq:a_heis_damp}) to Eq.~(\ref{eq:a_conj}) gives zero linear residual for $Z$-diagonal observables, where $w_{XY}$ vanishes, and recovers Eq.~(\ref{eq:gamma1_limit}) for Jordan--Wigner hopping strings, each of which carries two transverse endpoints.

\subsection{Three-fold causal cone and operator collinearity}
To bound $K_{ab}(o_x)$ by spatial locality, note first that the unfolded backward causal cone of $o_x$ in $U$ does not generally contain all contributing pairs, because an earlier fault can propagate forward and then be transported into the support of $o_x$ by the inverse pass $U^\dagger$ in the global three-fold circuit. To establish a sufficient support bound, assign an independent noise parameter $p_c$ to all three visits of each native gate $c$ in the $s = 3$ circuits, turning Eq.~(\ref{eq:a_q_s3}) into the mixed partial derivative
\begin{equation}
 K_{ab}(o_x) = \frac{1}{8}\left.\partial_{p_a}\partial_{p_b}\bigl(\langle o_x\rangle_{\loc,3} - \langle o_x\rangle_{\glob,3}\bigr)\right|_{\bm{p}=\bm{0}}.
 \label{eq:a_kab_deriv}
\end{equation}
Because every Pauli noise channel is trace-preserving, any gate outside the backward causal cone of $o_x$ in the three-fold local or global circuit drops out of the corresponding expectation value in Eq.~(\ref{eq:a_kab_deriv}). Consequently, $K_{ab}(o_x)$ vanishes unless both $a$ and $b$ belong to the joint three-fold cone in Eq.~(\ref{eq:cone3}). Under the norm bounds of Eq.~(\ref{eq:local_obs}), diamond-norm contraction bounds each pair contribution in proportion to the count $s_{ab}$ of local terms whose joint cone contains both $a$ and $b$; at fixed native depth $D$ on a bounded-degree lattice, each cone volume is bounded by an $O(1)$ constant $v_3$, yielding Eq.~(\ref{eq:locality_bound}).

Finally, on any finite-dimensional real space of Hermitian operators, uniform global-folding dominance across all observables holds if and only if the two error functionals are collinear:
\begin{align}
 \bigl|b_\glob(O)\bigr| &\le \bigl|b_\loc(O)\bigr| \quad (\forall O) \nonumber\\
 &\iff b_\glob = c_0 b_\loc, \quad |c_0| \le 1.
 \label{eq:a_collinear}
\end{align}
Sufficiency is immediate. For necessity, the inequality forces the kernel of $b_\loc$ to lie inside the kernel of $b_\glob$. Excluding the trivial case where $b_\loc$ vanishes identically, select an operator $O_*$ normalized so that $b_\loc(O_*)$ equals unity. For any Hermitian $O$, subtracting $b_\loc(O)O_*$ places the remainder in the kernel of $b_\loc$, and therefore in the kernel of $b_\glob$, which implies
\begin{equation}
 b_\glob(O) = c_0 b_\loc(O), \qquad c_0 = b_\glob(O_*),
 \label{eq:a_collinear_pf}
\end{equation}
with $|c_0|$ bounded by unity via the normalization of $O_*$, establishing Eq.~(\ref{eq:a_collinear}).

\begin{figure*}[t]
\includegraphics[width=\textwidth]{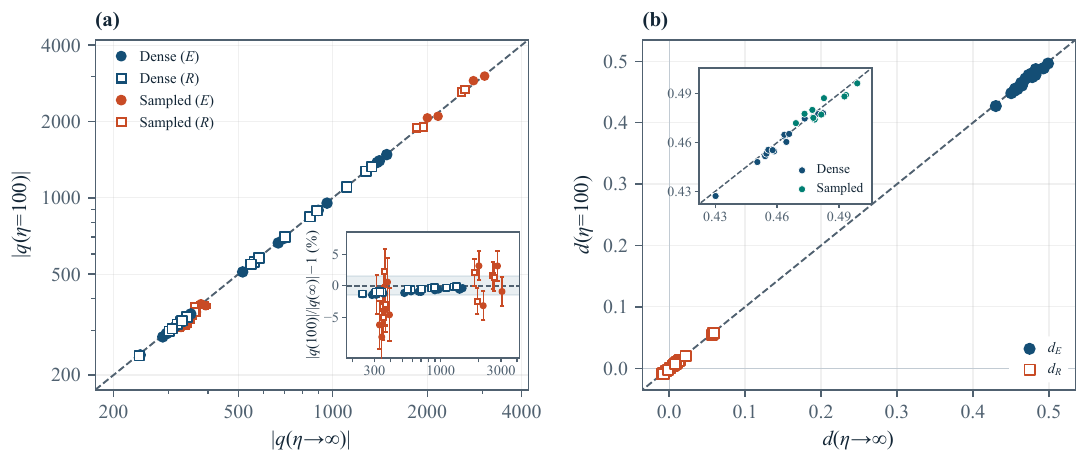}
\caption{\label{fig:eta}Consistency between pure ($\eta\to\infty$) and biased ($\eta=100$) post-gate dephasing ($\gamma=0.1$) across all 26 matched $t$--$V$ configurations (16 exact dense and 10 Monte Carlo sampled configurations, totaling 52 observable pairs and spanning $3\times2$--$8\times2$ ladders and $3\times3,4\times3$ grids across $\Lo$, $\Ru$, and $\mathrm{Compact}$). (a)~Log-log parity of $|q(\eta=100)|$ versus $|q(\eta\to\infty)|$ with $1\sigma$ error bars on single paired sampled batches; filled circles represent energy $E$ and open squares imbalance $R$. The inset shows relative differences $|q(100)|/|q(\infty)|-1$ in percent, lying within $1.45\%$ for all exact dense circuits (shaded band: $\pm1.5\%$) and within $2.0\sigma$ for all sampled pairs. (b)~First-order residuals $d_E$ and $d_R$, with $0.427\leq d_E\leq0.499$ and $-0.01\leq d_R\leq0.06$ across both dephasing regimes. The inset enlarges the energy residuals $d_E$, which agree within $0.88\%$ across all dense evaluations. In the nearly degenerate $5\times2$ $\mathrm{color}$ case, the tiny gap $d_E^{\Lo}-d_E^{\Ru}$ shifts from $-8.5\times10^{-4}$ ($\eta\to\infty$) to $+3.1\times10^{-3}$ ($\eta=100$).}
\end{figure*}

\begin{table*}[t]
\caption{\label{tab:compact}Comparison of $\Lo$, $\Ru$, and $\mathrm{Compact}$ across all six geometries under the bond-coloring schedule ($\eta\to\infty$, $\gamma=0.1$, post-gate noise), matching Fig.~\ref{f2}(c). Sampled rows report inverse-variance-weighted combinations of two independent pair-sampling batches with $1\sigma$ standard errors.}
\footnotesize
\setlength{\tabcolsep}{4.0pt}
\begin{ruledtabular}
\begin{tabular}{lcrrrr@{\hspace{14pt}}lcrrrr}
Lattice & Enc. & $n$ & $D$ & $|q_E|$ & $|q_R|$ & Lattice & Enc. & $n$ & $D$ & $|q_E|$ & $|q_R|$\\ \hline
$2\times 2$ & $\Lo$ & 4 & 74 & $84.7$ & $149.0$ & $5\times 2$ & $\Lo$ & 10 & 194 & $958.6$ & $892.0$\\
 & $\Ru$ & 4 & 78 & $82.0$ & $141.8$ & & $\Ru$ & 10 & 104 & $287.0$ & $308.0$\\
 & $\mathrm{Comp.}$ & 5 & 108 & $139.6$ & $220.7$ & & $\mathrm{Comp.}$ & 17 & 138 & $308.1\pm 8.4$ & $299.0\pm 7.1$\\ \hline
$3\times 2$ & $\Lo$ & 6 & 110 & $294.4$ & $327.4$ & $3\times 3$ & $\Lo$ & 9 & 161 & $670.1$ & $581.1$\\
 & $\Ru$ & 6 & 104 & $199.6$ & $230.8$ & & $\Ru$ & 9 & 165 & $516.0$ & $548.7$\\
 & $\mathrm{Comp.}$ & 10 & 135 & $243.3$ & $241.8$ & & $\mathrm{Comp.}$ & 15 & 157 & $354.6\pm 6.4$ & $313.3\pm 4.9$\\ \hline
$4\times 2$ & $\Lo$ & 8 & 166 & $582.9$ & $562.4$ & $4\times 3$ & $\Lo$ & 12 & 213 & $1408.5$ & $1106.7$\\
 & $\Ru$ & 8 & 104 & $262.0$ & $281.7$ & & $\Ru$ & 12 & 165 & $698.2$ & $705.3$\\
 & $\mathrm{Comp.}$ & 12 & 138 & $296.6$ & $301.3$ & & $\mathrm{Comp.}$ & 20 & 181 & $400.7\pm 8.4$ & $357.0\pm 6.4$
\end{tabular}
\end{ruledtabular}
\end{table*}

\section{Circuit Conventions, Sampling, and Consistency}
\label{app:conventions}
\subsection{Kicked Ising circuits and bulk Pauli propagation}
Our finite-size kicked Ising benchmarks run on open rectangular clusters of dimensions $(N/2)\times 2$ for even system sizes $N$ from $4$ to $10$, and $4\times 3$ for $N = 12$. With Pauli rotations defined in standard half-angle form, we evolve from the computational-basis N\'eel state with staggered sign $\epsilon_i=(-1)^{x_i+y_i}$ for two Floquet periods using parameters
\begin{align}
 R_P(\theta) &= e^{-i\theta P/2}, \nonumber\\
 (j, h_x, h_z, \delta t) &= (0.30, 0.35, 0.15, 0.25).
 \label{eq:b_ising_params}
\end{align}
Each period applies the nearest-neighbor $ZZ$ bond rotations (horizontal before vertical, even starting coordinates before odd), followed by single-site $X$ and $Z$ rotations on every qubit. Into the native Clifford and $R_Z$ gate set, single-site transverse rotations compile via Hadamard conjugation of $R_Z$, while each bond rotation compiles as
\begin{align}
 R_{Z_i Z_j}(j) &= \mathrm{CX}_{i,j}\,R_{Z_j}(j)\,\mathrm{CX}_{i,j} \nonumber\\
 &= H_j\,\mathrm{CZ}_{i,j}\,H_j\,R_{Z_j}(j)\,H_j\,\mathrm{CZ}_{i,j}\,H_j
 \label{eq:b_ising_decomp}
\end{align}
under the $\mathrm{CX}$ and $\mathrm{CZ}$ compilations, respectively. The diagonal energy component, transverse energy component, and staggered magnetization per site are
\begin{align}
 H_D &= \frac{1}{N\delta t}\Bigl(j\sum_{\langle ij\rangle} Z_i Z_j + h_z\sum_i Z_i\Bigr), \nonumber\\
 H_T &= \frac{h_x}{N\delta t}\sum_i X_i, \qquad
 R = \frac{1}{N}\sum_i \epsilon_i Z_i.
 \label{eq:b_ising_obs}
\end{align}
Dividing the rotation angles directly by $\delta t$ introduces a uniform factor of $2$ in $H_D$ and $H_T$ relative to the generator in Eq.~(\ref{eq:b_ising_params}), scaling all energy biases equally without affecting bias ratios or crossing points $\lambda$. On the twelve-qubit $4\times 3$ lattice, the two-period $\mathrm{CX}$ circuit contains $N_{2q} = 68$ two-qubit gates and $130$ single-qubit gates, whereas the $\mathrm{CZ}$ compilation adds $136$ Hadamard gates ($266$ single-qubit gates in total). Matching the expected per-pass fault weight between the two compilations at $\gamma = 0.1$ sets the rescaled fault probability
\begin{equation}
 p_{\mathrm{CZ}} = \frac{2 N_{2q} + \gamma N_{1q}^{\mathrm{CX}}}{2 N_{2q} + \gamma N_{1q}^{\mathrm{CZ}}}\,p \approx 0.9164\,p.
 \label{eq:b_pcz}
\end{equation}
On the twelve-qubit $\mathrm{CX}$ circuit at $p = 10^{-3}$, switching from post-gate to symmetric noise keeps the ratio of total energy displacement to the summed magnitudes of the two component displacements unchanged at $0.307$, while raising the corresponding global-bias ratio from $0.022$ to $0.268$.

\begin{table*}[t]
\caption{\label{tab:rev_counts}Left: Perturbative prediction of the 26 exact energy reversals and 30 non-reversals by truncating all four extrapolated biases jointly at $O(p^2)$ or $O(p^3)$. Right: Joint encoding preferences of $(E, R)$ across all 56 settings under fixed local, fixed global, and independent best-fold selection.}
\footnotesize
\setlength{\tabcolsep}{5.0pt}
\begin{ruledtabular}
\begin{tabular}{lrr@{\hspace{16pt}}llrrr}
Perturbative outcome & Full $O(p^2)$ & Full $O(p^3)$ & Energy & Imbalance & Local & Global & Best fold\\ \hline
Correctly predicted reversals & 4 & 24 & $\Lo$ & $\Lo$ & 2 & 2 & 5\\
Overpredicted reversals & 3 & 0 & $\Lo$ & $\Ru$ & 17 & 43 & 40\\
Non-reversals predicted & 27 & 30 & $\Ru$ & $\Lo$ & 8 & 3 & 2\\
Missed reversals & 22 & 2 & $\Ru$ & $\Ru$ & 29 & 8 & 9\\ \hline
Total settings & 56 & 56 & \multicolumn{2}{l}{Opposite encodings} & 25/56 & 46/56 & 42/56
\end{tabular}
\end{ruledtabular}
\end{table*}

To extract bulk weak-noise behavior free of finite-cluster edge effects, we average $H_D$, $H_T$, and $R$ over the central $2\times 2$ unit cell of an $18\times 18$ open square lattice via exact backward Heisenberg Pauli propagation~\cite{angrisani}. Over the six Floquet periods of the three-fold global circuit, a naive gate-by-gate light cone would reach the outer boundary of an $18\times 18$ cluster. However, single-qubit Pauli noise channels act simply as scalar damping factors in the Pauli basis, and single-site gates act strictly on-site. Consequently, each noisy $\mathrm{CX}$ bond block in Eq.~(\ref{eq:b_ising_decomp}) obeys the same Pauli-support selection rule as an ideal $ZZ$ rotation: it preserves the Pauli support of existing $Z$ operators up to scalar attenuation and can extend a non-identity Pauli string onto an adjacent site only by introducing a $Z$ factor there. Because that newly created $Z$ commutes with every remaining noisy bond block in the same interaction layer, operator support cannot cascade across multiple bonds within a single period, limiting growth of the $\ell_1$ support radius to at most one lattice spacing per period. Over six periods, the resulting operator support remains strictly inside the $18\times 18$ open lattice with all incident nearest-neighbor bonds retained, guaranteeing exact bulk values. At $\eta = 100$ and $\gamma = 0.1$, this bulk calculation yields the weak-noise susceptibilities and post-gate crossing roots
\begin{align}
 q_D &= -129.83, & q_T &= 68.36, \nonumber\\
 \lambda_m(0^+) &= 0.0509, & \lambda_\Delta &= 1.8991,
 \label{eq:b_bulk_vals}
\end{align}
corresponding to a post-gate global-folding window width of $1.85$. The bulk coefficients are $(d_E,q_E)=(0.03494,-61.47)$ and $(d_R,q_R)=(9.44\times10^{-4},35.25)$. Under symmetric noise, Eq.~(\ref{eq:width_sym}) gives leading bulk widths of $553p$ for $k = 2$ and $2.34\times 10^4 p^2$ for $k = 3$. Direct finite-noise calculations for $N = 8$--$12$ confirm the same powers of $p$ with prefactors specific to each cluster.

\subsection{Spinless $t$--$V$ circuits and fermionic encodings}
For the spinless $t$--$V$ model on an open $L\times Y$ lattice of $N$ sites, we prepare the checkerboard initial state and evolve for two first-order Trotter steps of duration $\delta t = 0.25$ at unit hopping $t$ and interaction strength $V$ equal to twice the hopping scale, applying the hopping layer before the nearest-neighbor interaction layer in each step. Mapping site occupation to computational-basis spin operators, the interaction energy component, hopping energy component, and staggered density imbalance per site are
\begin{align}
 n_i &= \frac{1-Z_i}{2}, \qquad
 R = \frac{1}{N}\sum_i \epsilon_i\Bigl(n_i-\frac{1}{2}\Bigr), \nonumber\\
 H_D &= \frac{V}{N}\sum_{\langle ij\rangle}\Bigl(n_i-\frac{1}{2}\Bigr)\Bigl(n_j-\frac{1}{2}\Bigr), \nonumber\\
 H_T &= -\frac{t}{N}\sum_{\langle ij\rangle}(c_i^\dagger c_j + c_j^\dagger c_i).
 \label{eq:b_tv_obs}
\end{align}
Under the Jordan--Wigner transformation, the longitudinal ($\Lo$) snake ordering numbers sites row by row with alternating direction across successive rows, while the rung ($\Ru$) snake ordering numbers sites column by column with alternating direction across successive columns:
\begin{align}
 j_{\Lo}(x,y) &= \begin{cases}
  Ly + x & (y \text{ even}),\\
  Ly + L - 1 - x & (y \text{ odd}),
 \end{cases} \nonumber\\
 j_{\Ru}(x,y) &= \begin{cases}
  Yx + y & (x \text{ even}),\\
  Yx + Y - 1 - y & (x \text{ odd}).
 \end{cases}
 \label{eq:b_snake}
\end{align}
Nonadjacent hopping terms are decomposed using shared $\mathrm{CX}$ parity ladders. Within each Trotter layer, the row-by-row ($\mathrm{HI}$) schedule sweeps horizontal bonds before vertical bonds across successive rows, whereas the bond-coloring ($\mathrm{color}$) schedule groups nonoverlapping vertical bonds by row parity (one color for $Y = 2$, two for $Y = 3$) followed by even and odd horizontal bond sublayers (two colors).

In the two-dimensional $\mathrm{Compact}$ encoding~\cite{derby}, the auxiliary register includes one face qubit on each interior even-parity plaquette together with the corresponding boundary half-faces of the open $L\times Y$ grid, yielding the total qubit counts $n$ and native circuit depths $D$ listed in Table~\ref{tab:compact}. Horizontal and vertical fermionic hopping edges couple locally to $Z$ and $X$ operators on adjacent face qubits; boundary half-faces are pinned to the $+1$ eigenstate of their incident Pauli operator, and interior four-edge plaquette stabilizers (together with a single commuting logical-sector pin where needed) are prepared deterministically in the initial stabilizer state without postselection.

\begin{figure*}[t]
\includegraphics[width=\textwidth]{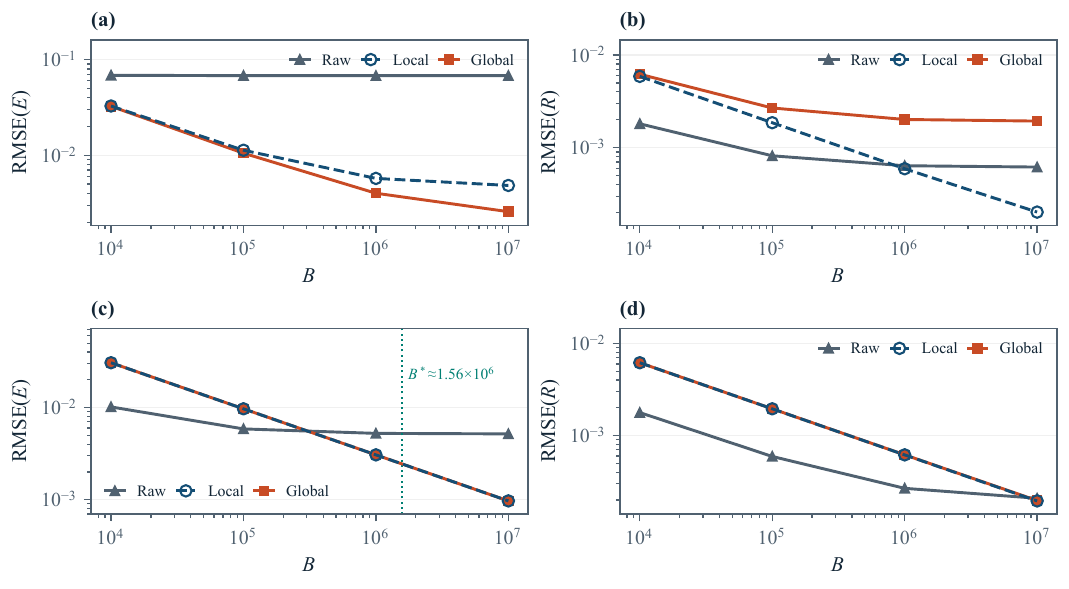}
\caption{\label{fig:rmse}Root-mean-squared error $\mathrm{RMSE}(O)$ for an estimate of observable $O$ versus total shot budget $B$ for the twelve-qubit $4\times3$ $\Lo$--$\mathrm{HI}$ spinless $t$--$V$ [(a)--(b)] and kicked Ising $\mathrm{CX}$ [(c)--(d)] benchmarks ($p=10^{-3}$, $\eta=100$, $\gamma=0.1$, post-gate noise, $k=2$). Panels (a) and (c) show energy $E$; panels (b) and (d) show density imbalance and staggered magnetization $R$, respectively. Raw denotes unmitigated estimation (gray triangles); the local and global folding curves are dashed with open circles and solid with squares, respectively. In $t$--$V$, global folding minimizes energy RMSE across practical budgets ($0.0105$ vs.\ $0.0113$ at $B=10^5$, $0.0040$ vs.\ $0.0057$ at $B=10^6$) while imbalance favors Raw at $B\leq10^5$ and Local at $B\geq10^6$. In kicked Ising, sampling variance overwhelms the $9.7\times$ energy bias reduction at $B\leq10^6$; global folding overtakes local folding only above $B^*\approx1.56\times10^6$ (dotted line).}
\end{figure*}

\subsection{Pair-sampling estimator and dephasing-bias consistency}
We evaluate the folding susceptibility $q$ by exact dense state-matrix enumeration on circuits of up to twelve qubits (all $L \le 6$ Jordan--Wigner ladders, $2\times 2$ through $4\times 2$ $\mathrm{Compact}$ ladders, and $3\times 3$ and $4\times 3$ Jordan--Wigner grids), and by unbiased Monte Carlo pair sampling on larger registers from $14$ to $20$ qubits ($L = 7$--$10$ Jordan--Wigner ladders and $5\times 2$, $3\times 3$, and $4\times 3$ $\mathrm{Compact}$ circuits). Expanding each gate's interaction-picture generator $\mathcal{Q}_a$ into elementary fault events indexed by $\alpha$ with positive rate weights $w_\alpha$ and total weight $W$, each event corresponds to conjugating a native single-Pauli fault $P_\alpha$ into a Hermitian unitary interaction-picture operator $\widetilde{P}_\alpha$, which generally becomes a linear combination of Pauli strings across non-Clifford $R_Z$ gates:
\begin{equation}
 \widetilde{P}_\alpha = U_\alpha^\dagger P_\alpha U_\alpha, \qquad
 \langle O\rangle_{\alpha\beta} = \pair{\mathrm{Ad}_{\widetilde{P}_\beta}\mathrm{Ad}_{\widetilde{P}_\alpha}}.
 \label{eq:b_pair_op}
\end{equation}
Here $\mathrm{Ad}_{\widetilde{P}}$ denotes unitary conjugation by $\widetilde{P}$, so $\langle O\rangle_{\alpha\beta}$ is the ideal-evolved expectation value when fault $\alpha$ acts before fault $\beta$. Drawing two events independently in proportion to their weights and sorting them chronologically ($\alpha < \beta$) selects every distinct ordered pair with probability proportional to $2 w_\alpha w_\beta / W^2$. Pairs sharing the same chronological rotation slot, including identical-event draws and same-gate pairs excluded from Eq.~(\ref{eq:q_comm}), are retained in the draw count with zero contribution rather than resampled, yielding the unbiased single-pair sample
\begin{equation}
 \hat{q}(\alpha,\beta) = \frac{W^2}{16}\bigl(\langle O\rangle_{\alpha\beta} - \langle O\rangle_{\beta\alpha}\bigr),
 \label{eq:b_pair_est}
\end{equation}
whose mean equals $q$ and whose uncertainty is quoted as the $1\sigma$ standard error across sampled pairs. In Fig.~\ref{f2}(c) and Table~\ref{tab:compact}, each sampled entry combines two independent runs via inverse-variance weighting.

Writing $K_{\alpha\beta}$ for the weighted commutator contribution of each elementary fault-event pair (distinct from the native gate-pair sum in Eq.~(\ref{eq:q_comm})), we quantify finite-size pair weight and internal sign cancellation by
\begin{equation}
 Q_{\mathrm{abs}} = \sum_{\alpha<\beta} |K_{\alpha\beta}|, \qquad
 C = \frac{\bigl|\sum_{\alpha<\beta} K_{\alpha\beta}\bigr|}{Q_{\mathrm{abs}}}.
 \label{eq:b_qabs}
\end{equation}
Evaluating Eq.~(\ref{eq:b_qabs}) for energy under the $\mathrm{color}$ schedule confirms both mechanisms on finite lattices. On the $L = 10$ ladder, switching from $\Lo$ to $\Ru$ cuts $Q_{\mathrm{abs}}$ from $6082$ to $497$ while lowering $C$ from $0.90$ to $0.65$; on the $4\times 3$ grid, moving from $\Ru$ to $\mathrm{Compact}$ reduces $Q_{\mathrm{abs}}$ from $919$ to $680$ and $C$ from $0.76$ to $0.60$. Finally, Fig.~\ref{fig:eta} benchmarks the pure-dephasing ($\eta \to \infty$) approximation against biased dephasing ($\eta = 100$) across 26 matched $t$--$V$ circuits, confirming close quantitative agreement for $q$ and $d_E$ across the two dephasing regimes, aside from small sign shifts in nearly degenerate encoding differences noted in Fig.~\ref{fig:eta}.

\section{Reversal Statistics and Finite-Shot Analysis}
\label{app:finite_shot}
Table~\ref{tab:rev_counts} details the perturbative breakdown across all 56 finite-noise ladder configurations alongside the joint encoding preferences of energy $E$ and staggered density imbalance $R$. Near the upper $\mathrm{HI}$ crossover at $L = 6$ and $p = 5\times 10^{-4}$, terms of order $O(p^4)$ and higher keep the exact global gap negative at $-62.2\times 10^{-6}$, favoring $\Lo$, whereas the cubic truncation has already crossed to $+11.7\times 10^{-6}$. Across the same 56-point parameter scan, holding the encoding fixed while comparing local and global folding yields no finite-noise protocol crossings for energy, whereas density imbalance exhibits 11 crossings at intermediate fault probabilities between $2.98\times 10^{-5}$ and $2.70\times 10^{-4}$.

To model finite measurement statistics on the twelve-qubit benchmarks, we partition the Pauli terms of each observable into qubit-wise commuting measurement groups $g$~\cite{verteletskyi,yen}. Measuring group $g$ once at odd fold factor $s_j$ yields a single-shot linear combination of commuting Pauli operators whose variance incorporates intra-group covariances on the noisy folded state,
\begin{equation}
 \sigma_{jg}^2 = \sum_{\alpha,\beta\in g} h_\alpha h_\beta \bigl(\langle P_\alpha P_\beta\rangle_j - \langle P_\alpha\rangle_j \langle P_\beta\rangle_j\bigr).
 \label{eq:c_group_var}
\end{equation}
Assigning $B_{jg}$ shots to group $g$ at fold factor $s_j$ subject to a fixed total budget $B$ gives the Richardson estimator sampling variance
\begin{equation}
 \mathrm{Var}(\hat{O}_F) = \sum_{j,g} \frac{w_j^2 \sigma_{jg}^2}{B_{jg}}.
 \label{eq:c_ext_var}
\end{equation}
Minimizing Eq.~(\ref{eq:c_ext_var}) continuously via Lagrange multipliers using the exact known group variances allocates shots in proportion to $|w_j|\sigma_{jg}$, providing an idealized theoretical optimum that neglects variance-estimation overhead; unmitigated ($\mathrm{Raw}$) estimation assigns the entire budget to $s_0 = 1$ with unit weight. Rounding the continuous optimum to integer shot counts gives the RMSE curves plotted in Fig.~\ref{fig:rmse} for both twelve-qubit benchmarks.

\bibliography{references}
\end{document}